\documentclass[12pt]{article}
\usepackage{amsmath}
\usepackage{amsthm}
\usepackage{amsfonts}
\usepackage{graphicx}
\usepackage{latexsym}
\usepackage{amssymb}
\usepackage{color}
\usepackage{url}

\usepackage{xfrac}

\DeclareMathAlphabet{\mathbfsl}{OT1}{ppl}{b}{it} 

\makeatletter
\DeclareRobustCommand{\nsbinom}{\genfrac[]\z@{}}
\makeatother

\newcommand{\abs}[1]{\left|#1\right|}

\newcommand{\field}[1]{\mathbb{#1}}

\newcommand{\Z}{\field{Z}}

\newcommand{\F}{\field{F}}

\newcommand{\cA}{{\cal A}}
\newcommand{\cB}{{\cal B}}
\newcommand{\cC}{{\cal C}}

\newcommand{\cT}{{\cal T}}

\newcommand{\cQ}{{\cal Q}}

\newcommand{\cM}{{\cal M}}

\newcommand{\mmod}{{\mbox{mod}}}

\newcommand{\bldc}{{\mathbf{c}}}
\newcommand{\bldd}{{\mathbf{d}}}

\newcommand{\bldu}{{\mathbf{u}}}
\newcommand{\bldv}{{\mathbf{v}}}
\newcommand{\bldx}{{\mathbf{x}}}
\newcommand{\bldy}{{\mathbf{y}}}

\newcommand{\TZ}{{\mathrm{0}}}
\newcommand{\TA}{{\mathrm{\alpha}}}

\newcommand{\Type}[1]{{Type~${#1}$}}

\newcommand{\linadd}{\kern1pt\mbox{\small$\boxplus$}\kern1pt}

\newcommand{\supp}[1]{ \text{supp} ({#1}) }
\newcommand{\wt}[1]{ \text{wt} ({#1}) }

\newtheorem{definition}{Definition}
\newtheorem{theorem}{Theorem}
\newtheorem{lemma}{Lemma}

\newtheorem{corollary}{Corollary}

\newtheorem{example}{Example}

\theoremstyle{definition}

\newtheorem{construction}{Construction}

\begin{document}

\bibliographystyle{plain}

\title{Alphabet Sizes of MDS-Like Constant-Weight Codes}

\author{
{\sc Xuan Wang}\thanks{School of Mathematical Sciences, Anhui University, Hefei 230601, China,
e-mail: {\tt wang$\_$xuan$\_$ah@163.com}.} \and
{\sc Tuvi Etzion}\thanks{Department of Computer Science, Technion, Israel Institute of Technology, Haifa 3200003, Israel,
e-mail: {\tt etzion@cs.technion.ac.il}.} \and
{\sc Minjia Shi}\thanks{School of Mathematical Sciences, Anhui University, Hefei 230601, China,
e-mail: {\tt smjwcl.good@163.com}.}}

\maketitle

\begin{abstract}
MDS codes are arguably the most investigated codes in coding theory.
Constant-weight codes are also a very important family in coding theory, but they are not contained in the family of MDS codes.
We study constant-weight codes for which every $w$-subset of coordinates supports an orthogonal
array of strength ${w-d+1}$ on the nonzero alphabet, where $d$ is the required Hamming distance.
At $d = w$ these are MDS constant-weight codes (MDSCWCs) and more generally they are called multiple orthogonal arrays
constant-weight codes (MOACWCs) when $d \leq w$. We give a few constructions for these codes and consider some related bounds on the
alphabet size given their length $n$, weight $w$, and minimum distance $d$.
In particular, five symbols are necessary and sufficient for an MOACWC
of length five, weight four, and minimum distance three. We give sufficient conditions at larger alphabet
sizes and determine several small alphabet thresholds.
\end{abstract}

\vspace{0.5cm}





\newpage
\section{Introduction}

Maximum distance separable (MDS) codes are arguably the most researched codes over non-binary finite fields
and have many applications in the real world. However, their possible parameters are constrained by some bounds
and it is conjectured that their known parameters are the only possible existence parameters for such codes.
For $q \geq 2$, the orthogonal arrays considered in this paper are equivalent to MDS codes which need not be linear.
The possible parameters of these arrays are also constrained by bounds.

A code $\cC$ is a collection of words of some length $n$. We assume that every general code, including an MDS code
or an orthogonal array viewed as a code, contains the all-zero word. When an array is displayed with a different
set of symbols, the convention applies after independent relabeling in each coordinate. Constant-weight codes are
defined separately and are exempt from the zero-word assumption.

The \emph{(Hamming) distance} $\bldd (\bldx,\bldy)$ between two words $\bldx=(x_1,x_2,\ldots,x_n)$ and $\bldy=(y_1,y_2,\ldots,y_n)$
is the number of components in which they differ. In other words
$$
\bldd (\bldx,\bldy) \triangleq \abs{ \{ i~:~ x_i \neq y_i, ~~ 1 \leq i \leq n \}}.
$$
The \emph{minimum distance} of a subset $\cC$ of words is the smallest distance between any two distinct words of $\cC$.
When the code consists of a single codeword any $d \leq n$ can serve as the minimum distance.
An $[n,k,d]_q$ linear code is a $k$ dimensional subspace of $\F_q^n$, with minimum distance $d$,
where $\F_q$ is the finite field with $q$ elements.
An $(n,M,d)_q$ code is a subset of size $M$ of $\Z_q^n$ with minimum distance $d$.

The \emph{Singleton bound} defined first  in~\cite{Sin64} and in parallel in~\cite{GoPo64} for an $(n,M,d)_q$ code $\cC$ asserts that
\begin{equation}
\label{eq:nonLsingle}
M \leq q^{n-d+1}
\end{equation}
and if $\cC$ is an $[n,k,d]_q$ code, then
\begin{equation}
\label{eq:singleton}
k \leq n-d+1 .
\end{equation}
A linear code that meets the bound of~({\ref{eq:singleton}}) with equality is called an \emph{MDS code}.
More generally, an $(n,M,d)_q$ code $\cC$ that meets the bound of~(\ref{eq:nonLsingle}) with equality is called an MDS code.
An \emph{orthogonal array} OA$(t,n,q)$ is a $q^t \times n$ matrix $\cA$ over an alphabet $\Sigma$ with $q$ letters, such that
in the projection of $\cA$ on any $t$ columns each $t$-tuple over $\Sigma$ appears exactly once.
The integer $t$ is called the \emph{strength} of the array.
For $q\geq 2$ an OA$(t,n,q)$ is equivalent to an $(n,q^t,n-t+1)_q$ MDS code, since
$d=n-t+1$ and $q^t=q^{n-d+1}$.

For a word $\bldx=(x_1,x_2,\ldots,x_n)$ over an alphabet $Q$, the \emph{support} of $\bldx$, $\supp{\bldx}$,
is the subset of nonzero coordinates in $\bldx$, i.e.,
$$
\supp{\bldx} \triangleq \{ i ~:~ x_i \neq 0,~ 1 \leq i \leq n \} ~.
$$
The \emph{weight} of $\bldx$, $\wt{\bldx}$, is the number of nonzero coordinates in $\bldx$,
i.e.,
$$
\wt{\bldx} \triangleq \Big| \{i ~:~ x_i \neq 0,~ 1 \leq i \leq n \} \Big| = \Big| \supp{x} \Big| ~.
$$
An $(n,d,w)_q$ \emph{constant-weight code} $\cC$ is a subset of $\Z_q^n$ with codewords of length $n$, weight~$w$, and
minimum distance~$d$.
There are two types of constant-weight codes that can be connected to the codewords of minimum weight in an MDS code.
It is well-known that the number of codewords of minimum weight $d$ in an $(n,M,d)_q$ MDS code is $\binom{n}{d} (q-1)$.
Motivated by the fact that MDS codes are quite restricted in their parameters, we would like to know whether
constant-weight codes with similar properties of minimum weight codewords of MDS codes exist.
(The distinction between $(n,d,w)_q$ constant-weight code and $(n,M,d)_q$ MDS code should be understood
from the context.)
To this end we define two types of such codes.

\begin{definition}
\label{def:MDSCWC}
An $(n,w)_q$ \emph{maximum distance separable constant-weight code} (in short, ${\text{MDSCWC}}$) is an $(n,w,w)_q$
constant-weight code~$\cC$, over $\Z_q$, such that
each subset of $w$ coordinates is the support of exactly $q-1$ codewords.
In other words, the code $\cC$ has $\binom{n}{w} (q-1)$ codewords.
\hfill\quad $\blacksquare $
\end{definition}

\begin{definition}
\label{def:MOACWC}
An $(n,d,w)_q$ \emph{multiple orthogonal arrays constant weight code} (in short, MOACWC) is a constant-weight code,
where $1 \leq d \leq w$. For each $w$-subset $S$ of coordinates, the codewords whose support is $S$, restricted to the coordinates of $S$, form
an OA$(w-d+1,w,q-1)$ with exactly $(q-1)^{w-d+1}$ rows. For $q=2$, a support carries the unique codeword on its one symbol.

\hfill\quad $\blacksquare $
\end{definition}

When $d=w$ an MOACWC is an MDSCWC and when $n=w$ and $q\geq 3$, relabeling a chosen row as the all-zero row gives an MDS code over $q-1$ symbols.
In other words, an MOACWC is a structure that connects MDS codes and MDSCWCs.
MDSCWCs and MOACWCs are also interesting since they are contained in the family of codes known as diameter perfect codes~\cite{AAK01,Etz22,Etz22a}.
Hence, these codes are the largest possible given their length, weight, minimum distance, and alphabet size.
MDSCWCs were defined in~\cite{Etz97} and MOACWCs were defined in~\cite{Etz22}.
Our goal in this paper is to find new constructions for MDSCWCs and MOACWCs.
We will be interested in finding bounds on the following four concepts.

Let $n$ and $w$ be integers such that $1 \leq w \leq n$.
\begin{enumerate}
\item Let $q_m(w,n)$ be the smallest alphabet size for which there exists an $(n,w)_q$ $\textup{MDSCWC}$.
What is the value of $q_m(w,n)$?

\item Let $q_s(w,n)$ be the smallest alphabet size such that there exists an $(n,w)_q$ MDSCWC for every $q \geq q_s(w,n)$.
What is the value of $q_s(w,n)$?

\item Assume that for a given $n$, $w$, and $d$, an $(n,d,w)_q$ MOACWC exists for some $q$.
Let $q_m(w,n,d)$ be the smallest alphabet size for which there exists an $(n,d,w)_q$ MOACWC.
What is the value of $q_m(w,n,d)$?

\item Assume that for a given $n$, $w$, and $d$, an $(n,d,w)_q$ MOACWC exists for some $q$.
Let $q_s(w,n,d)$ be the smallest alphabet size such that there exists an $(n,d,w)_q$ MOACWC for every $q \geq q_s(w,n,d)$.
Note that $q_s(w,n,d)$ always exist. What is the value of $q_s(w,n,d)$?
\end{enumerate}

The rest of this paper is organized as follows. In Section~\ref{sec:preli}, the background for our problems and the known results are introduced.
The section will be divided into three subsections. The first will be for known parameters of MDS codes and orthogonal arrays.
The second will be devoted to the known results on MDSCWCs, and the third to the known results on MOACWCs.
In Section~\ref{sec:shortened} three types of shortenings and their associated codes are introduced.
The type of codes obtained by shortening MDSCWCs and MOACWCs with these three types of shortenings will be proved.
In Section~\ref{sec:MDS} new constructions for MDSCWCs are presented and in
Section~\ref{sec:MOA} new constructions for MOACWCs are presented.
Section~\ref{sec:smallA} presents the new bounds on the smallest alphabet size that are obtained in our paper.
Conclusions and future research are given in Section~\ref{sec:conclude}.

\section{Preliminaries}
\label{sec:preli}

This section is devoted to the known results on the two structures which are the main target of the paper, namely, MDSCWCs and MOACWCs,
and also to the structure heavily used in their construction, namely MDS codes or orthogonal arrays in the nonlinear case.

\subsection{MDS codes and orthogonal arrays}
\label{sec:MDSOAs}

MDS codes and orthogonal arrays exist for restricted values of their parameters (see~\cite[pp. 317--331]{McSl77}).
\begin{theorem}
\label{thm:MDS_conjecture}
Let $s$ be a prime power and $2 \leq t \leq n-2$. If $n \leq s+1$, then there exists an OA$(t,n,s)$ from an extended Reed-Solomon
code. For even $s\geq 4$, there exists also an OA$(t,s+2,s)$ at $t=3$ and $t=s-1$.
\end{theorem}

For small length of words, i.e., OA$(t,n,q)$ with small $n$, there are more orthogonal arrays with alphabet size
which is not a prime power. For $t=2$ they are heavily connected to the concept of Latin squares and orthogonal Latin squares.

\begin{definition}
A \emph{Latin square of order $q$} is a $q \times q$ array in which each row and each column is a permutation of a given $q$-set.
Two $q \times q$ Latin squares $\cA$ and $\cB$ are \emph{orthogonal} if all the ordered pairs $( \cA(i,j),\cB(i,j) )$, $1 \leq i,j \leq q$,
are distinct.
\end{definition}

The following theorem, connecting Latin squares and orthogonal arrays, is folklore.
\begin{theorem}
For $q \geq 2$,
there exists an OA$(2,n,q)$ if and only if there exists a set with $n-2$ mutually orthogonal Latin squares (in short, MOLS) of order $q$.
\end{theorem}

Let $N(q)$ be the maximum number of mutually orthogonal Latin squares (MOLS) of order $q$.
Then for $N(q)$ we have the following results (see \cite[p. 162]{CoDi07}).
\begin{enumerate}
    \item $1 \leq N(q) \leq q-1$ if $q > 2$.
    \item $N(q) = q-1$ if $q$ is a prime power.
    \item $N(q_1 q_2 \cdots q_k) \geq \min (q_i - 1)$, where each $q_i$ is a prime power.
\end{enumerate}


\begin{lemma}
\label{lem:basicOAs}
For given positive integers $q \geq 2$ we have the following orthogonal arrays.
    \begin{enumerate}
        \item[\textup{(1)}] There exists an $OA(2,4,q)$ for $q \notin \{ 2, 6\}$.

        \item[\textup{(2)}] There exists an $OA(2,5,q)$ for $q \notin \{ 2,3,6,10 \}$.

        \item[\textup{(3)}] There exists an $OA(2,6,q)$ for $q \notin \{ 2,3,4,6,10,22 \}$.

        \item[\textup{(4)}] There exists an $OA(2,7,q)$ for $q >6$, $q \notin \{10,14,15,20,22,26,30,34,38,46 \}$.

        \item[\textup{(5)}] There exists an $OA(3,5,q)$ for $q \in \{ q: q \geqslant 4, q \not\equiv 2 \pmod{4} \}$.

        \item[\textup{(6)}] There exists an $OA(3,6,q)$ for $q \in \{ q: \gcd(q,4) \neq 2, \gcd(q, 18) \neq 3 \}$.
    \end{enumerate}
\end{lemma}
\begin{proof}
The existence of an $OA(2,k,q)$ is equivalent to existence of $k - 2$ mutually orthogonal Latin squares (MOLS) of order $q$, denoted as $k-2$ $MOLS(q)$.
Parts \textup{(1)} and \textup{(2)} follow from Theorems 3.37, 3.39, and 3.44 on pages 163--166 in~\cite{CoDi07}.
For part \textup{(1)} see also~\cite{BSP-CJM} for the existence of two orthogonal Latin squares of order $q\equiv 2~(\mmod~4)$, $q > 6$.
Parts \textup{(3)} and \textup{(4)} follow from Theorem 3.1 in~\cite{AbJu13}.
Parts \textup{(5)} and \textup{(6)} follow from Theorems 2.5, 3.8, and 4.2 in~\cite{JiYi10}.
\end{proof}
Some new results concerning the existence of OA$(3,5,q)$ appear in~\cite{LiCa24} and concerning OA$(3,6,q)$ appear in~\cite{LiCa26}.

The following important result appeared already in Bush~\cite{Bus52}.
\begin{lemma}
\label{lem:Bush}
Let $t$, $k$ be positive integers such that
$1 \leq t \leq k$ and let $q_i$, $1 \leq i \leq m$ be $m$ distinct integers, such that $q_i \geq 2$.
If there exists an $OA(t,k,q_i)$ for each $1 \leq i \leq m$, then there exists an $OA(t,k, \prod_{i=1}^m q_i )$.
\end{lemma}

There are some well-known bounds on the tradeoff between $t$, $n$, and $q$ for an OA$(t,n,q)$ (see for example~\cite[pp. 11-16]{Rag71}).
In Theorems~\ref{thm:b_OA1},~\ref{thm:b_OA2}, and~\ref{thm:b_OA3} we assume that $q \geq 2$.

\begin{theorem}
\label{thm:b_OA1}
If there exists an OA$(2,n,q)$ then $n \leq q +1$.
\end{theorem}
\begin{theorem}
\label{thm:b_OA2}
Assume that there exists an OA$(t,n,q)$, where $t \geq 3$ and $q \geq t$.
\begin{enumerate}
\item If $q$ is even then $n \leq q+t-1$.

\item If $q$ is odd then $n \leq q+t-2$.
\end{enumerate}
\end{theorem}
\begin{theorem}
\label{thm:b_OA3}
If there exists an OA$(t,n,q)$, where $q \leq t$, then $n \leq t+1$.
\end{theorem}

\subsection{MDSCWCs}
\label{sec:MDSCWC}

The following results of this subsection were proved in~\cite{Etz97}.

\begin{theorem}
\label{thm:const_union}
If there exists an $(n,w)_{q_1}$ MDSCWC and an $(n,w)_{q_2}$ MDSCWC, then there exists an $(n,w)_{q_1+q_2 -1}$ MDSCWC.
\end{theorem}
\begin{corollary}
If there exists an $(n,w)_q$ MDSCWC then for every $r \geq 2$ there exists an $(n,w)_{r(q-1)+1}$ MDSCWC.
\end{corollary}
\begin{corollary}
If there exists an $(n,w)_{q_1}$ MDSCWC and an $(n,w)_{q_2}$ MDSCWC, then there exists an $(n,w)_{q_1 q_2}$ MDSCWC.
\end{corollary}

\begin{lemma}
\label{lem:short1}
If $n>w$ and there exists an $(n,w)_q$ MDSCWC then there exists an $(n-1,w)_q$ MDSCWC.
\end{lemma}

\begin{lemma}
If $n \geq 3$, $q \geq 2$, and
there exists an OA$(2,n,q)$, then there exists an $(n-1,n-2)_{q+1}$ MDSCWC.
\end{lemma}

\begin{theorem}
For each $n$ and $w$ there exists a $q_0$ such that for each $q \geq q_0$ there exists an $(n,w)_q$ MDSCWC.
\end{theorem}

\begin{theorem}
\label{thm:num8}
Assume there exists an $(n,w)_q$ MDSCWC.
\begin{enumerate}
\item If $w \geq 3$ then $q \geq n-w+2$ which implies that $q_m (w,n) \geq n-w+2$.

\item If $w \leq n-1$ then $q \geq w$ which implies that $q_m (w,n) \geq w$.
\end{enumerate}
\end{theorem}

\begin{corollary}
\label{cor:upper_qm}
If $2^m \geq n-1$ and $m \geq 2$, then $q_m  (w,n) \leq 2^{2m+1} -2^{m+2} -2^{m+1} +3$.
\end{corollary}

\subsection{MOACWCs}
\label{sec:MOACWC}

All the results regarding MOACWCs were proved in~\cite{Etz22}.

\begin{theorem}
\label{thm:main_MOA-CW}
Let $\cM$ be an OA$(t,n,q)$ over $Q$, where $Q=\{1,2,\ldots,q \}$.
Assume further that ${q \geq \binom{n-1}{\ell}}$ for a given $\ell$, $1 \leq \ell \leq n-t-1$, where $t \geq 2$.
Then, there exists an $(n-1,n-t-\ell+1,n-\ell-1)_{q+1}$ code with $\binom{n-1}{n-\ell-1} q^{t-1}$ codewords.
\end{theorem}
\begin{corollary}
When $t=2$ the code of Theorem~\ref{thm:main_MOA-CW} is an $(n-1,n-\ell-1)_{q+1}$ MDSCWC.
\end{corollary}
\begin{corollary}
\label{cor:main_MOA-CW}
When $t>2$ the code of Theorem~\ref{thm:main_MOA-CW} is an $(n-1,n-t-\ell+1,n-\ell-1)_{q+1}$ MOACWC.
\end{corollary}

\begin{theorem}
\label{thm:first_shorten}
Let $n>w$.
\begin{enumerate}
\item If there exists an $(n,d,w)_q$ MOACWC, then there exists an $(n-1,d,w)_q$ MOACWC.

\item If $d \geq 2$ and there exists an $(n,d,w)_q$ MOACWC, then there exists an $(n-1,d-1,w-1)_q$ MOACWC.
\end{enumerate}
\end{theorem}

By Definition~\ref{def:MOACWC}, for each subset of $w$ coordinates the $(q-1)^{w-d+1}$ codewords with this support,
restricted to these coordinates, form an OA$(w-d+1,w,q-1)$. For $q \geq 3$ we can apply the bounds of
Theorems~\ref{thm:b_OA1},~\ref{thm:b_OA2}, and~\ref{thm:b_OA3} with $q-1$ in place of $q$, whenever their respective
hypotheses are satisfied.

The next bound presents a tradeoff between the length, the weight, and the alphabet size of the code. It is interesting to note that
the minimum distance does not appear in the bound.
\begin{theorem}
\label{thm:tradeoff_mds-cw}
If $d \geq 3$ and there exists an $(n,d,w)_q$ MOACWC, then $n \leq q+w-2$ (equivalently, $q \geq n-w+2$).
\end{theorem}

\section{Three Types of Shortened Codes}
\label{sec:shortened}

Shortening is a very common operation in coding theory. In block design two types of shortening are known and the associated designs
are called the {\bf \emph{derived designs}} and the {\bf \emph{residual designs}}.
We define three types of shortening and apply them to MDSCWCs and MOACWCs.

In coding theory one type of shortening is usually discussed.
For a code $\cC$ over $\Z_q$ the shortened code is obtained by taking the codewords which have a \emph{zero} in a given
coordinate and deleting this coordinate. If $q=2$, shortening on \emph{ones} is obtained by taking the complement code,
applying shortening on \emph{zeros}, and complementing the shortened code. For any $q$, shortening on a nonzero symbol
$\alpha$ can be obtained by interchanging $0$ and $\alpha$ in the given coordinate and then shortening on zeros.
To be more specific we define three types of shortened codes.
For simplicity and w.l.o.g. we assume that the shortening is always done on the last coordinate.
The shortening will be on an $(n,d,w)_q$ constant-weight code $\cC$ over $\Sigma_q=\Z_q$. The parameters of the outcome
from the shortening are relatively simple to analyze and for each shortening a related lemma will be given.

The first type is shortening based on the codewords in which the last coordinate has a \emph{zero}.
The obtained code, denoted by $\cC_0$, will be called \Type{\TZ}, and it is defined as follows.
$$
\cC_0 \triangleq \{ \bldc  ~:~ (\bldc,0) \in \cC \}~.
$$

\begin{lemma}
\label{lem:Out_C0}
If $\cC$ is an $(n,d,w)_q$ code, over $\Z_q$, and $\cC_0$ is nonempty, then $\cC_0$ is a constant-weight code
of length $n-1$ and weight $w$, over $\Z_q$, and any two distinct codewords of $\cC_0$ have distance at least $d$.
\end{lemma}

The second type is shortening based on the codewords in which the last coordinate has a nonzero symbol $\alpha \in \Sigma_q \setminus \{0\}$.
The obtained code, denoted by $\cC_\alpha$, will be called \Type{\TA}, and it is defined as follows.
$$
\cC_\alpha \triangleq \{ \bldc ~:~ (\bldc,\alpha) \in \cC \} ~.
$$
For this type $q-1$ codes are defined as there are $q-1$ nonzero symbols in $\Sigma_q$.

\begin{lemma}
\label{lem:Out_Calpha}
If $\cC$ is an $(n,d,w)_q$ constant-weight code, over $\Z_q$, and $\cC_\alpha$ is nonempty, then $\cC_\alpha$ is a constant-weight code
of length $n-1$ and weight $w-1$, over $\Z_q$, and any two distinct codewords of $\cC_\alpha$ have at least distance $d$.
\end{lemma}

The third type is shortening based on the codewords in which the last coordinate has a nonzero symbol.
The obtained code, denoted by $\cC_\Delta$, will be called \Type{\Delta}, and it is defined as follows.
$$
\cC_\Delta \triangleq \{ \bldc ~:~ (\bldc,\beta) \in \cC, ~ \beta \in \Sigma_q \setminus \{0\} \}~.
$$

\begin{lemma}
\label{lem:Out_Cbeta}
If $\cC$ is an $(n,d,w)_q$ constant-weight code, over $\Z_q$, and $\cC_\Delta$ is nonempty, then $\cC_\Delta$ is a constant-weight code
of length $n-1$ and weight $w-1$, over $\Z_q$, and any two distinct codewords of $\cC_\Delta$ have distance at least $d-1$.
\end{lemma}

There are a few simple connections between the four codes, $\cC$ and its three shortened codes $\cC_0$, $\cC_\alpha$,
and $\cC_\Delta$. These connections are summarized in the following lemma.
\begin{lemma}
Let $\cC$ be an $(n,d,w)_q$ constant-weight code over $\Z_q$ and $\cC_0$, $\cC_\alpha$, and $\cC_\Delta$ its shortened codes.
These codes have the following connections between them.
\begin{itemize}
\item $\cC_0 \cap \cC_\Delta = \varnothing$.

\item $\cC_\Delta = \bigcup_{\alpha \in \Sigma_q \setminus \{ 0 \}} \cC_\alpha$.

\item For $\alpha \in \Sigma_q \setminus \{ 0 \}$ we have $\cC_0 \cap C_\alpha = \varnothing$.

\item For two different symbols $\alpha_1, \alpha_2 \in \Sigma_q \setminus \{ 0 \}$
we have $\cC_{\alpha_1} \cap \cC_{\alpha_2} = \varnothing$, unless $d=1$.

\item When $d \geq 2$, we have $\abs{\cC} = \abs{\cC_0 \cup \cC_\Delta}= \abs{\cC_0} + \abs{\cC_\Delta}$.
\end{itemize}
\end{lemma}

We now apply the three types of shortening on MDSCWCs and MOACWCs.

\begin{theorem}
\label{thm:shortMDS}
Let $\cC$ be an $(n,w)_q$ MDSCWC, where $n>w$.
\begin{itemize}
\item [\textup{(1)}] The code $\cC_0$ is an $(n-1,w)_q$ MDSCWC.

\item [\textup{(2)}] The code $\cC_\alpha$ is an $(n-1,w,w-1)_q$ code.

\item [\textup{(3)}] If $w \geq 2$, then the code $\cC_\Delta$ is an $(n-1,w-1)_q$ MDSCWC.
\end{itemize}
\end{theorem}
\begin{proof}
The proofs for these three claims are straightforward.
\item [(1)] Any $w$ coordinates of $\cC$ are supports of exactly $q-1$ codewords.
Therefore any $w$ coordinates which do not include the last coordinate are supports of exactly
$q-1$ codewords. By Lemma~\ref{lem:Out_C0} any two distinct words of $\cC_0$ have distance at least $w$
and hence $\cC_0$ is an $(n-1,w)_q$ MDSCWC.

\item [(2)] Since each subset of $w$ coordinates is the support of exactly $q-1$ codewords of $\cC$ and the minimum distance is $w$,
each nonzero symbol appears exactly once in each of these coordinates among the $q-1$ codewords. Adjoin the
last coordinate to any subset of $w-1$ of the first $n-1$ coordinates. Exactly one of the $q-1$ codewords with this
support has the symbol $\alpha$ in the last coordinate. Hence the chosen subset is the support of exactly one codeword of $\cC_\alpha$.
The retained codewords have the same symbol $\alpha$ in the last coordinate, so deleting it preserves their pairwise distances.
Thus, $\cC_\alpha$ is an $(n-1,w,w-1)_q$ code.

\item [(3)]  Any $w$ coordinates of $\cC$ are supports of exactly $q-1$ codewords.
Therefore any set of $w-1$ coordinates of the first $n-1$ coordinates, extended by adjoining the last coordinate, is the support of exactly
$q-1$ codewords. Since the same coordinate was removed from each codeword, it follows that the minimum distance of $\cC_\Delta$
can be dropped by at most one compared to $\cC$ and hence $\cC_\Delta$ is an $(n-1,w-1)_q$ MDSCWC.
\end{proof}

For the next theorem see also Theorem~\ref{thm:first_shorten}.
\begin{theorem}
\label{thm:shortMOA}
Let $\cC$ be an $(n,d,w)_q$ MOACWC, where $n>w>d$.
\begin{itemize}
\item [(1)] The code $\cC_0$ is an $(n-1,d,w)_q$ MOACWC.

\item [(2)] The code $\cC_\alpha$ is an $(n-1,d,w-1)_q$ code which is either an MOACWC if $d < w-1$ or
an $(n-1,w-1)_q$ MDSCWC if $d=w-1$.

\item [(3)] If $d \geq 2$, then the code $\cC_\Delta$ is an $(n-1,d-1,w-1)_q$ MOACWC.
\end{itemize}
\end{theorem}
\begin{proof}
The proofs for these three claims are straightforward.
\item [(1)] Any $w$ coordinates of $\cC$ are supports of exactly $(q-1)^{w-d+1}$ codewords (i.e., an OA$(w-d+1,w,q-1)$).
Therefore any $w$ coordinates which do not include the last coordinate are supports of exactly $(q-1)^{w-d+1}$ codewords.
By Lemma~\ref{lem:Out_C0} any two distinct words of $\cC_0$ have distance at least $d$
and hence $\cC_0$ is an $(n-1,d,w)_q$ MOACWC.

\item [(2)] Adjoin the last coordinate to any subset of $w-1$ of the first $n-1$ coordinates. On these $w$ coordinates
the codewords of $\cC$ with this support form an OA$(w-d+1,w,q-1)$. Exactly $(q-1)^{w-d}$ of the $(q-1)^{w-d+1}$
codewords have the symbol $\alpha$ in the last coordinate. Hence the chosen subset is the support of exactly $(q-1)^{w-d}$
codewords of $\cC_\alpha$. By Lemma~\ref{lem:Out_Calpha}, any two distinct codewords of $\cC_\alpha$ have distance at least $d$.
If $d<w-1$, fixing $\alpha$ and deleting the last coordinate
gives an OA$(w-d,w-1, q-1)$ on the chosen subset, and hence $\cC_\alpha$ is an MOACWC. If $d=w-1$, each subset of $w-1$
coordinates is the support of exactly $q-1$ codewords and $\cC_\alpha$ is an $(n-1,w-1)_q$ MDSCWC.

\item [(3)]  is proved exactly as in Theorem~\ref{thm:shortMDS}(3).
\end{proof}

\section{New Constructions for MDSCWCs}
\label{sec:MDS}

This section is devoted to three new constructions of MDSCWCs that provide three families of codes with different parameters.

\begin{construction}
\label{con:q+1,q,q-1}
Let $q \geq 2$ be a prime power. For each $a,b \in \F_q$ consider the function $f_{(a,b)}: \F_q \longrightarrow \F_q$ defined by
$$
f_{(a,b)}(x) = a x + b, ~~ a,b \in \F_q ~.
$$

Define a code $\cC$ with one codeword, $\bldc (a,b)$, for each $(a,b) \in \F_q \times \F_q$. The coordinates of a codeword in $\cC$ will
be the elements of $\F_q$. For such a pair $(a,b)$ the $i$-th coordinate, $i \in \F_q$, of a codeword
$\bldc (a,b)$, $c_i \in \F_q \cup \{ \infty \}$, is defined by
$$
c_i =
\begin{cases}
    f_{(a,b)}(i)  & i \in \F_q \setminus \{ a \}, \\
    \infty  & i = a.
\end{cases}
$$

Finally, we use any bijection from $\F_q \cup \{ \infty \}$ to $\Z_{q+1}$, where the $\infty$ is mapped to $0$.
This bijection is applied on the symbols of the codewords in $\cC$ to obtain the final code $\cC'$.
\hfill\quad $\blacksquare $
\end{construction}

\begin{theorem}
\label{thm:q_q-1_q+1}
The code $\cC'$ obtained in Construction~\ref{con:q+1,q,q-1} is a $(q,q-1)_{q+1}$ MDSCWC.
\end{theorem}
\begin{proof}
Each codeword in $\cC$ is associated with a different ordered pair $(a,b)$, $a,b \in \F_q$ and therefore the
number of codewords in $\cC$ and $\cC'$ is $q^2$ as required by a $(q,q-1)_{q+1}$ MDSCWC.

For two distinct ordered pairs $(a_1,b_1)$ and $(a_2,b_2)$, where $a_1,a_2,b_1,b_2 \in \F_q$, and their related codewords $\bldc(a_1,b_1)$
and $\bldc(a_2,b_2)$, we have to prove that the distance between $\bldc(a_1,b_1)$ and $\bldc(a_2,b_2)$ is at least $q-1$.
We distinguish between two cases depending whether $a_1 =a_2$ or $a_1 \neq a_2$.

\noindent
{\bf Case 1:} If $a_1=a_2=a$ then $b_1 \neq b_2$. By the definition of the function $f$ we have that
for each $i \in \F_q \setminus \{ a \}$, $f_{(a,b_2)} (i) - f_{(a,b_1)} (i) = b_2 - b_1$ which
implies that $\bldc(a,b_1)$ and $\bldc(a,b_2)$ differ in every coordinate, except for the $a$-th coordinate and hence $d(\bldc(a,b_1),\bldc(a,b_2))=q-1$.

\noindent
{\bf Case 2:} If $a_1 \neq a_2$ then the two words differ at positions $a_1$ and $a_2$. At any other position $i$, their entries agree exactly
when $a_1 i +b_1 = a_2 i +b_2$, or equivalently when
\begin{equation}
\label{eq:equal_f}
i= \frac{b_2 - b_1}{a_1 -a_2}.
\end{equation}
Hence, by (\ref{eq:equal_f}) we have that
$a_1 i + b_1 = a_2 i + b_2$ only for one $i \in \F_q$ which implies that $d(\bldc(a_1,b_1),\bldc(a_2,b_2)) \geq q-1$.

Finally, each codeword of $\cC$ has exactly one coordinate with the value $\infty$ and hence each codeword of $\cC'$
has weight $q-1$. For each $\alpha \in \F_q$, the $q$ choices of $b$ give exactly the $q$ codewords of $\cC'$ whose
support is $\F_q \setminus \{ \alpha \}$. Hence $\cC'$ is a $(q,q-1)_{q+1}$ MDSCWC.
\end{proof}

\begin{example}
The following $(5,4)_6$ MDSCWC was constructed by Construction~\ref{con:q+1,q,q-1}. It has the following codewords:
$$
    \begin{matrix}
        0 1 1 1 1 & 5 0 2 3 4 & 5 2 0 1 3 & 5 3 1 0 2 & 5 4 3 2 0 \\
        0 2 2 2 2 & 1 0 3 4 5 & 1 3 0 2 4 & 1 4 2 0 3 & 1 5 4 3 0 \\
        0 3 3 3 3 & 2 0 4 5 1 & 2 4 0 3 5 & 2 5 3 0 4 & 2 1 5 4 0 \\
        0 4 4 4 4 & 3 0 5 1 2 & 3 5 0 4 1 & 3 1 4 0 5 & 3 2 1 5 0 \\
        0 5 5 5 5 & 4 0 1 2 3 & 4 1 0 5 2 & 4 2 5 0 1 & 4 3 2 1 0 \\
    \end{matrix}
$$
\hfill\quad $\blacksquare $
\end{example}

\vspace{1.5cm}

\begin{construction}
\label{con:q+1,q,3}
Let $q \geq 3$ be a prime power and let $\cT$ be the set of $\binom{q}{3}$ triples of $\F_q$.
For each $a \in \F_q$ and $B=\{\alpha,\beta,\gamma\} \in \cT$
consider the function $g_{(a,B)}: \F_q \longrightarrow \F_q$ defined by
$$
g_{(a,B)}(x) = a + (\alpha+\beta+\gamma)x, ~~ a \in \F_q,~ B=\{\alpha,\beta,\gamma\} \in \cT ~.
$$

We define a code $\cC$ with one codeword for each $a \in \F_q$ and $B=\{\alpha,\beta,\gamma \} \in \cT$. The coordinates of a codeword in $\cC$ will
be the elements of $\F_q$. For such a pair $(a,B)$ the $i$-th coordinate, $i \in \F_q$, of a codeword $\bldc (a,B)$, $c_i \in \F_q \cup \{ \infty \}$,
is defined by
$$
c_i =
\begin{cases}
    g_{(a,B)}(i)  & i \in B, \\
    \infty  & i \notin B.
\end{cases}
$$

Finally, we use any bijection from $\F_q \cup \{ \infty \}$ to $\Z_{q+1}$, where the $\infty$ is mapped to $0$.
This bijection is applied on the symbols of the codewords in $\cC$ to obtain the final code $\cC'$.
\hfill\quad $\blacksquare $
\end{construction}

\begin{theorem}
\label{thm:q_3_q+1}
The code $\cC'$ obtained in Construction~\ref{con:q+1,q,3} is a $(q,3)_{q+1}$ MDSCWC.
\end{theorem}
\begin{proof}
Each codeword in $\cC$ is associated with a different pair $(a,B)$, $a \in \F_q$ and $B$ is a triple of $\F_q$. Therefore, the
number of codewords in $\cC$ and $\cC'$ is $\binom{q}{3} q$ as required by a $(q,3)_{q+1}$ MDSCWC.

For two distinct pairs $(a_1,B_1=\{\alpha_1,\beta_1,\gamma_1 \})$ and $(a_2,B_2=\{\alpha_2,\beta_2,\gamma_2 \})$, where $a_1,a_2 \in \F_q$,
$B_1,B_2 \in \cT$, and their related codewords $\bldc(a_1,B_1)$
and $\bldc(a_2,B_2)$, we have to prove that the distance between $\bldc(a_1,B_1)$ and $\bldc(a_2,B_2)$ is at least $3$.
We distinguish between two cases depending whether $B_1 =B_2$ or $B_1 \neq B_2$.

\noindent
{\bf Case 1:} If $B_1=B_2=B=\{\alpha,\beta,\gamma \}$ then $a_1 \neq a_2$. By the definition of the function $g$ we have that
for each $i \in B$, $g_{(a_2,B)} (i) - g_{(a_1,B)} (i) = a_2 - a_1$ which
implies that $\bldc(a_1,B)$ and $\bldc(a_2,B)$ differ exactly in the three coordinates $\alpha,\beta,\gamma$ that do not have an $\infty$ value,
and hence $d(\bldc(a_1,B),\bldc(a_2,B))=3$.

\noindent
{\bf Case 2:} If $B_1 \neq B_2$ and the two triples intersect in at most one element, then the Hamming distance
between $\bldc(a_1,B_1)$ and $\bldc(a_2,B_2)$ is at least 4. Hence, we only have to consider the case that $B_1$ and $B_2$
share exactly two elements, i.e., w.l.o.g. $B_1=\{\alpha,\beta,\gamma_1 \}$ and $B_2=\{\alpha,\beta,\gamma_2 \}$, where $\gamma_1 \neq \gamma_2$.
By the definition of the entries in a codeword of $\cC$ it follows that $\bldc(a_1,B_1)$ and $\bldc(a_2,B_2)$ have different
values in coordinates $\gamma_1$ and $\gamma_2$. Hence, it is sufficient to show that they have a different value
in one more coordinate. Assume that they have the same values in coordinate $\alpha$ and
the same values in coordinate $\beta$. This implies that
$$
(\alpha + \beta + \gamma_1) \alpha + a_1 = (\alpha + \beta + \gamma_2) \alpha + a_2,
$$
and
$$
(\alpha + \beta + \gamma_1) \beta + a_1 = (\alpha + \beta + \gamma_2) \beta + a_2 ~.
$$
Subtracting one equation from the other implies that
$$
(\alpha + \beta + \gamma_1) (\beta - \alpha)= (\alpha + \beta + \gamma_2) (\beta - \alpha),
$$
i.e., $(\gamma_2 - \gamma_1)(\beta - \alpha)=0$, which implies that $\gamma_1 = \gamma_2$ or $\alpha = \beta$, a contradiction.
Hence, $d(\bldc(a_1,B_1),\bldc(a_2,B_2)) \geq 3$.

Finally, each codeword of $\cC$ has exactly $q-3$ coordinates with the value $\infty$ and hence each codeword of $\cC'$
has weight $3$, which implies that $\cC'$ is a $(q,3)_{q+1}$ MDSCWC.
\end{proof}

\begin{example}
The following $(5,3)_6$ MDSCWC was constructed by Construction~\ref{con:q+1,q,3}. It has the following codewords:
$$
    \begin{matrix}
        53100 & 54020 & 55005 & 50550 & 50204 & 50013 & 01230 & 02403 & 03042 & 00321 \\
        14200 & 15030 & 11001 & 10110 & 10305 & 10024 & 02340 & 03504 & 04053 & 00432 \\
        25300 & 21040 & 22002 & 20220 & 20401 & 20035 & 03450 & 04105 & 05014 & 00543 \\
        31400 & 32050 & 33003 & 30330 & 30502 & 30041 & 04510 & 05201 & 01025 & 00154 \\
        42500 & 43010 & 44004 & 40440 & 40103 & 40052 & 05120 & 01302 & 02031 & 00215
    \end{matrix}
$$
\hfill\quad $\blacksquare $
\end{example}

\vspace{1.5cm}

\begin{construction}
\label{con:q+1,q,4}
Let $q \geq 4$ be a prime power and let $\cQ$ be the set of $\binom{q}{4}$ quadruples of $\F_q$.
For each $a \in \F_q$ and $B=\{\alpha,\beta,\gamma,\delta\} \in \cQ$
consider the function $g_{(a,B)}: \F_q \longrightarrow \F_q$ defined by
$$
g_{(a,B)}(x) = a + (\alpha+\beta+\gamma +\delta)x, ~~ a \in \F_q,~~ B=\{\alpha,\beta,\gamma,\delta\} \in \cQ ~.
$$

We define a code $\cC$ with one codeword for each $a \in \F_q$ and $B=\{\alpha,\beta,\gamma,\delta \} \in \cQ$. The coordinates of a codeword in $\cC$ will
be the elements of $\F_q$. For such a pair $(a,B)$ the $i$-th coordinate, $i \in \F_q$, of a codeword $\bldc (a,B)$, $c_i \in \F_q \cup \{ \infty \}$,
is defined by
$$
c_i =
\begin{cases}
    g_{(a,B)}(i)  & i \in B, \\
    \infty  & i \notin B.
\end{cases}
$$

Finally, we use any bijection from $\F_q \cup \{ \infty \}$ to $\Z_{q+1}$, where the $\infty$ is mapped to $0$.
This bijection is applied on the symbols of the codewords in $\cC$ to obtain the final code $\cC'$.
\hfill\quad $\blacksquare $
\end{construction}

\begin{theorem}
\label{thm:q_4_q+1}
The code $\cC'$ obtained in Construction~\ref{con:q+1,q,4} is a $(q,4)_{q+1}$ MDSCWC.
\end{theorem}
\begin{proof}
Each codeword in $\cC$ is associated with a different pair $(a,B)$, $a \in \F_q$ and $B$ is a quadruple of $\F_q$. Therefore, the
number of codewords in $\cC$ and $\cC'$ is $\binom{q}{4} q$ as required by a $(q,4)_{q+1}$ MDSCWC.

For two distinct pairs $(a_1,B_1=\{\alpha_1,\beta_1,\gamma_1,\delta_1 \})$ and $(a_2,B_2=\{\alpha_2,\beta_2,\gamma_2,\delta_2 \})$,
where $a_1,a_2 \in \F_q$,
$B_1,B_2 \in \cQ$, and their related codewords $\bldc(a_1,B_1)$
and $\bldc(a_2,B_2)$, we have to prove that the distance between $\bldc(a_1,B_1)$ and $\bldc(a_2,B_2)$ is at least $4$.
We distinguish between two cases depending whether $B_1 =B_2$ or $B_1 \neq B_2$.

\noindent
{\bf Case 1:} If $B_1=B_2=B=\{\alpha,\beta,\gamma,\delta \}$ then $a_1 \neq a_2$. By the definition of the function~$g$ we have that
for each $i \in B$, $g_{(a_2,B)} (i) - g_{(a_1,B)} (i) = a_2 - a_1$ which
implies that $\bldc(a_1,B)$ and $\bldc(a_2,B)$ differ exactly in the four coordinates $\alpha,\beta,\gamma,\delta$ that do not have an $\infty$ value,
and hence $d(\bldc(a_1,B),\bldc(a_2,B))=4$.

\noindent
{\bf Case 2:} If $B_1 \neq B_2$ and the two quadruples intersect in at most two elements, then the Hamming distance
between $\bldc(a_1,B_1)$ and $\bldc(a_2,B_2)$ is at least 4. Hence, we only have to consider the case that $B_1$ and $B_2$
share exactly three elements, i.e., w.l.o.g. $B_1=\{\alpha,\beta,\gamma,\delta_1 \}$ and $B_2=\{\alpha,\beta,\gamma,\delta_2 \}$,
where $\delta_1 \neq \delta_2$.
By the definition of the entries in a codeword of $\cC$ it follows that $\bldc(a_1,B_1)$ and $\bldc(a_2,B_2)$ have different
values in coordinates $\delta_1$ and $\delta_2$. Hence, it is sufficient to show that they have different values
in at least two more coordinates out of $\alpha$, $\beta$, and $\gamma$.
W.l.o.g. assume that they have the same values in coordinate $\alpha$ and
the same values in coordinate $\beta$. This implies that
$$
(\alpha + \beta + \gamma + \delta_1) \alpha + a_1 = (\alpha + \beta + \gamma +\delta_2) \alpha + a_2,
$$
and
$$
(\alpha + \beta + \gamma +\delta_1) \beta + a_1 = (\alpha + \beta + \gamma +\delta_2) \beta + a_2 ~.
$$
Subtracting one equation from the other implies that
$$
(\alpha + \beta + \gamma +\delta_1) (\beta - \alpha)= (\alpha + \beta + \gamma +\delta_2) (\beta - \alpha),
$$
i.e., $(\delta_2 - \delta_1)(\beta - \alpha)=0$, which implies that $\delta_1 = \delta_2$ or $\alpha = \beta$, a contradiction.
Hence, $d(\bldc(a_1,B_1),\bldc(a_2,B_2)) \geq 4$.

Finally, each codeword of $\cC$ has exactly $q-4$ coordinates with the value $\infty$ and hence each codeword of $\cC'$
has weight $4$, which implies that $\cC'$ is a $(q,4)_{q+1}$ MDSCWC.
\end{proof}

\begin{example}
The following $(5,4)_6$ MDSCWC was constructed by Construction~\ref{con:q+1,q,4}. It has the following codewords:
$$
\begin{matrix}
        51230 & 52403 & 53042 & 50321 & 05555 \\
        12340 & 13504 & 14053 & 10432 & 01111 \\
        23450 & 24105 & 25014 & 20543 & 02222 \\
        34510 & 35201 & 31025 & 30154 & 03333 \\
        45120 & 41302 & 42031 & 40215 & 04444 \\
\end{matrix}
$$
\hfill\quad $\blacksquare $
\end{example}

\section{New Constructions for MOACWCs}
\label{sec:MOA}

For $d<w$ we have the constructions for MOACWCs given by Theorem~\ref{thm:main_MOA-CW} and those obtained from them by
shortening (Theorem~\ref{thm:shortMOA}). In this section we provide some more constructions yielding new MOACWCs and
expanding our knowledge of the parameters for which they exist.

\begin{lemma}
\label{lem:MOAw=2}
For each $q \geq 2$ and $n > w \geq 2$ there exists an $(n,2,w)_q$ MOACWC.
\end{lemma}
\begin{proof}
On each $w$-subset of coordinates we can construct an $(w,(q-1)^{w-1},2)_{q-1}$ MDS code for $q\geq 3$, relabel its symbols by the
$q-1$ nonzero symbols, and put \emph{zero} outside that set. For $q=2$, use the unique word over the one-symbol
alphabet on each support. Since each two codewords with different supports have at least two distinct coordinates,
it follows that their distance is at least $2$ and hence the constructed code is an $(n,2,w)_q$ MOACWC.
\end{proof}

We are going to consider now a product construction for constant weight codes that will be very useful in obtaining new parameters
for MOACWCs.

\begin{construction}
\label{con:product}
Let $\bldu = (u_1, \dots, u_n) \in \Z_{q_1}^n$ be a word over $\Z_{q_1}$ of length $n$, weight $w$,
and support $\mathrm{supp}(\bldu) = \{i_1, \dots, i_w \}$, where $i_1<i_2<\dots<i_w$.
Let $\bldv = (v_1, \dots, v_w) \in \Z_{q_2}^w$ be a word of length $w$ over $\Z_{q_2}$.
Define a $q$-ary word $\bldc$, over the alphabet $(\Z_{q_1} \setminus \{0\}) \times \Z_{q_2} \cup \{(0,0)\}$, i.e., $q = q_2(q_1-1)+1$, by
$$
\bldc = \bldu \otimes \bldv = (c_1, \dots, c_n),~~c_{i_j} = (u_{i_j},v_j), ~~ 1 \leq j \leq w,
$$
and $c_\ell = (0,0)$ otherwise.

Let $\cC_1$ be a constant-weight code of length $n$ and weight $w$ over $\Z_{q_1}$,
and let $\cC_2$ be a code of length $w$ over $\Z_{q_2}$. Define
$$
\cC_1 \otimes \cC_2 = \{ \bldu \otimes \bldv : \bldu \in \cC_1, \bldv \in \cC_2 \}.
$$
\hfill\quad $\blacksquare $
\end{construction}

\begin{theorem}
\label{thm:construct-MOACW}
If $\cC_1$ is an $(n,d,w)_{q_1}$ MOACWC and $\cC_2$ is an OA$(w-d+1,w,q_2)$,
then $\cC=\cC_1 \otimes \cC_2$ is an $(n,d,w)_q$ MOACWC, where $q = q_2(q_1-1)+1$.
\end{theorem}
\begin{proof}
Let $\bldc_1 = \bldu_1 \otimes \bldv_1$ and $\bldc_2 = \bldu_2 \otimes \bldv_2$ be two codewords of $\cC$,
where $\bldu_i \in \cC_1$ and $\bldv_i \in \cC_2$ for $i=1,2$.
Clearly, $\bldc_1 \neq \bldc_2$ if and only if $\bldu_1 \neq \bldu_2$ or $\bldv_1 \neq \bldv_2$.
Hence, the number of codewords in $\cC$ is
$$
|C_1| \cdot |C_2| = \binom{n}{w} (q_1-1)^{w-d+1} \cdot q_2^{w-d+1} = \binom{n}{w} (q-1)^{w-d+1},
$$
where $q = q_2(q_1-1) +1$.
If $\bldu_1 = \bldu_2$ then $\bldv_1 \neq \bldv_2$, and hence $d(\bldc_1, \bldc_2) \geq d(\bldv_1, \bldv_2) \geq d$.
If $\bldu_1 \neq \bldu_2$ then $d(\bldc_1, \bldc_2) \geq d(\bldu_1, \bldu_2) \geq d$.
Thus, $\cC$ is an $(n,d,w)_q$ MOACWC.
\end{proof}

\begin{theorem}
\label{thm:5,3,4,q+1}
There exists a $(5,3,4)_{q+1}$ MOACWC if one of the following conditions holds.
\begin{enumerate}
\item[\textup{(M1)}] $q \geq 5$ is odd.

\item[\textup{(M2)}] $q$ is a multiple of $8$.

\item[\textup{(M3)}] $q \geq 20$ is a multiple of $4$ (not divisible by $8$).

\item[\textup{(M4)}] $q$ is even (not divisible by $4$) and has at least two prime factors (not necessarily distinct) greater than $4$.

\item[\textup{(M5)}] $q=12$.
\end{enumerate}
\end{theorem}
\begin{proof}
The proof uses an OA$(3,6,q)$ for some values of $q\geq 5$ and an OA$(2,4,q_2)$ in the applications of Theorem~\ref{thm:construct-MOACW}. By
Theorem~\ref{thm:main_MOA-CW} and Corollary~\ref{cor:main_MOA-CW}, if $q\geq 5$ and there exists an OA$(3,6,q)$, then there exists a $(5,3,4)_{q+1}$ MOACWC
($n=6$, $t=3$, $\ell = 1$ in Theorem~\ref{thm:main_MOA-CW}). Sufficient conditions for the existence of an OA$(3,6,q)$ are given in
Lemma~\ref{lem:basicOAs}(6). Finally, by Lemma~\ref{lem:basicOAs}(1) there exists an OA$(2,4,q_2)$ for $q_2 \geq 2$, $q_2 \notin \{2,6 \}$.

\begin{enumerate}
\item[(M1)] If $q \geq 5$ is a prime power Theorem~\ref{thm:MDS_conjecture} gives an OA$(3,6,q)$, and we are done.
If $q$ is not a prime power, then let $q = p_1^{s_1} p_{2}^{s_2} \cdots p_{k}^{s_k}$ be the factorization of~$q$,
where $p_1 < p_2 < \dots < p_k$ are distinct primes and $s_i >0$ for $1 \leq i \le k$.
If for all $1 \leq i \leq k$, we have $p_{i}^{s_i} \geq 5$, then by Theorem~\ref{thm:MDS_conjecture}
and Lemma~\ref{lem:Bush} there exists an OA$(3,6,q)$ and we are done.
Otherwise, $p_1^{s_1} = 3$ and let $q_1 = q/3$, $q_2 = 3$,
$\cC_1$ be the $(5,3,4)_{q_1 + 1}$ MOACWC, whose existence is guaranteed since $q_1 \geq 5$, and $\cC_2$ be the $OA(2,4,q_2)$.
By Construction~\ref{con:product} and Theorem~\ref{thm:construct-MOACW},
there exists an $(5,3,4)_{q+1}$ MOACWC with alphabet size $q + 1 = q_1 q_2 + 1$.

\item[(M2)] If $q \geq 8$ is a power of $2$, then by Theorem~\ref{thm:MDS_conjecture} there exists an OA$(3,6,q)$ and we are done.
If $q$ is not a power of $2$, then let $q = p_1^{s_1} p_{2}^{s_2} \cdots p_{k}^{s_k}$ be the factorization of $q$,
where $2 = p_1 < p_2 < \dots < p_k$ are distinct primes, $s_i > 0$ for $2 \leq i \leq k$, and $s_1 \geq 3$.
Let $q_1 = 2^{s_1} > 5$ and $q_2 = q / q_1$.
Since $q_2 \geq 3$ is odd, it follows that there exists an $OA(2,4,q_2)$.
Let $\cC_1$ be the $(5,3,4)_{q_1 + 1}$ MOACWC, whose existence is guaranteed by the power of two case above
and let $C_2$ be the OA$(2,4,q_2)$.
By Construction~\ref{con:product} and Theorem~\ref{thm:construct-MOACW},
there exists an $(5,3,4)_{q+1}$ MOACWC with alphabet size $q + 1 = q_1 q_2 + 1$.

\item[(M3)] Let $q = 4 p_2^{s_2} \cdots p_{k}^{s_k}$ be the factorization of $q$, where $2  < p_2 < \dots < p_k$ are distinct primes.
Let $q_1 = q/4 \geq 5$ ($q_1$ is an odd integer since $8$ does not divide $q$) and let $q_2 = 4$.
By~(M1) there exists an $(5,3,4)_{q_1+1}$ MOACWC $\cC_1$ and let $\cC_2$ be the OA$(2,4,4)$.
By Construction~\ref{con:product} and Theorem~\ref{thm:construct-MOACW}, there exists an $(5,3,4)_{q+1}$ MOACWC with alphabet size $q + 1 = 4 q_1+ 1$.

\item[(M4)] Let $q = 2 p_2^{s_2} \cdots p_{k}^{s_k}$ be the factorization of $q$, where $2 < p_2 < \dots < p_k$ are distinct primes.
Let $m_1, m_2$ be the two prime factors of $q$, where $m_1,m_2 \geq 5$.
Let $q_1 = m_1 \geq 5$ and $q_2 = q/q_1$. Since $q_1$ is odd it satisfies~(M1) and hence
there exists an $(5,3,4)_{q_1+1}$ MOACWC $\cC_1$.
Moreover, since $q_2 = q/q_1 \geq 2m_2 \geq 10$ there exists an OA$(2,4,q_2)$~$\cC_2$.
By Construction~\ref{con:product} and Theorem~\ref{thm:construct-MOACW},
there exists an $(5,3,4)_{q+1}$ MOACWC with alphabet size $q + 1 = q_1 q_2 + 1$.

\item[(M5)] There exists an OA$(3,6,12)$ by \cite[Corollary 3.3 and Lemma 3.5]{JiYi10}.
\end{enumerate}
\end{proof}

Using elementary combinatorics or by computer search we prove the following lemma.
\begin{lemma}
\label{lem:smallNoE}
A $(5,3,4)_q$ MOACWC with $q \leq 4$ cannot exist.
\end{lemma}

A $(5,3,4)_5$ MOACWC contains $80$ codewords and the following $80$ codewords form one such example.
$$
\begin{array}{|c|c|c|c|c|c|c|c|c|c|}
\hline
01122 & 03113 & 10111 & 30124 & 11034 & 31023 & 11302 & 31101 & 11420 & 31230 \\
01243 & 03232 & 10222 & 30213 & 12043 & 32014 & 12401 & 32202 & 12310 & 32140 \\
01331 & 03344 & 10333 & 30342 & 13012 & 33041 & 13104 & 33303 & 13240 & 33410 \\
01414 & 03421 & 10444 & 30431 & 14021 & 34032 & 14203 & 34404 & 14130 & 34320 \\
02134 & 04141 & 20143 & 40132 & 21011 & 41042 & 21403 & 41204 & 21340 & 41110 \\
02211 & 04224 & 20234 & 40241 & 22022 & 42031 & 22304 & 42103 & 22430 & 42220 \\
02323 & 04312 & 20321 & 40314 & 23033 & 43024 & 23201 & 43402 & 23120 & 43330 \\
02442 & 04433 & 20412 & 40423 & 24044 & 44013 & 24102 & 44301 & 24210 & 44440 \\
\hline
\end{array}
$$

\begin{corollary}
There exists a $(5,3,4)_{q+1}$ MOACWC for every $q \geq 4$ when
$$
q \notin \{6,18,54\} \cup \{2p,6p ~:~ p\geq 5 ~ \textup{is~prime} \},
$$
and there is no such code for $q \in \{1,2,3,6\}$.
\end{corollary}
\begin{proof}
Odd $q \geq 5$ follows from (M1). An $(5,3,4)_5$ MOACWC is explicitly given to solve $q=4$.
All the other multiples of four follow from (M2), (M3), and (M5).

For $q \equiv 2~(\mmod~4)$ let $q=2 \cdot 3^e m$ with $\gcd (m,6)=1$. If $m$ has at least two prime factors with
multiplicity, then use (M4). If $m=p$ is prime and $e \geq 2$, lift seed $p$ by an OA$(2,4,2 \cdot 3^e)$ via Theorem~\ref{thm:construct-MOACW}.
If $m=1$ and $e \geq 4$ lift seed $9$ by an OA$(2,4,2 \cdot 3^{e-2})$. In both cases the multiplier is at least $18$, so Lemma~\ref{lem:basicOAs}(1)
gives the array. The cases left are $2$, $6$, $18$, $54$ and the displayed $2p$, $6p$ families. Lemma~\ref{lem:smallNoE}
excludes $q=1,2,3$, and the nonexistence of OA$(2,4,6)$ excludes $q=6$.
\end{proof}

\begin{corollary}
If $q_s (4,5,3)$ exists then $q_s(4,5,3) \geq 8$.
\end{corollary}

\begin{corollary}
$q_m (4,5,3) =5$.
\end{corollary}

The following theorem was proved by Bespalov~\cite{Bes22}.
\begin{theorem}
\label{thm:noMDS1}
There is no MDS code of length $q+2$, size $q^{q-1}$, and minimum distance 4, when $q$ is odd.
\end{theorem}

\begin{theorem}
Let $s \geq 3$ be odd and $\delta \geq 0$. For $L\geq s+\delta+2$ there is no $(L,\delta +4,s+\delta +2)_{s+1}$ MOACWC.
\end{theorem}
\begin{proof}
Assume there exists an $(L,\delta +4,s+\delta +2)_{s+1}$ MOACWC. Each support array would have length $s+\delta+2$ and strength $s-1$.
Projection onto any $s+2$ columns preserves strength $s-1$, contradicting Theorem~\ref{thm:noMDS1}.
\end{proof}

\begin{theorem}
Let $q \geq n \geq 3$, where $q$ is a prime power. For $w=3,4$ with $w \leq n$, and also for $w=n-1$, we have
$$
q_s(w,n) \leq (q-2)(q-1)+1.
$$
\end{theorem}
\begin{proof}
An MDS code of length $n$ over $\F_q$ with distance $w$ provides an MDSCWC of length $n$
and weight $w$ on alphabet of size q, by taking its minimum weight codewords.

With alphabet of size $q + 1$, Theorem~\ref{thm:q_3_q+1} gives a code of length $q$ and weight $3$ and Theorem~\ref{thm:q_4_q+1} gives a
code of length $q$ and weight $4$. Retain only words with support in a fixed $n$-set and restrict to that
set. This preserves the distance and all q words per surviving support. For weight $w = n-1$, start
with Theorem~\ref{thm:q_q-1_q+1} at length $q$ and weight $q-1$. Apply Type $\Delta$ shortening
exactly $q-n$ times. Each step reduces
both length and weight by one while preserving the alphabet size. The resulting code has
length $n$ and weight $n-1$. The case $w = 2$ already follows from Lemma~\ref{lem:MOAw=2}.

The two codes have $q-1$ and $q$ nonzero symbols, respectively. These numbers are coprime.
By Theorem~\ref{thm:const_union} and the Frobenius
conductor theorem, there exists an MDSCWC with any number of nonzero symbols at least $(q-2)(q-1)$.
Including the \emph{zero} element implies the stated bound.
\end{proof}

\section{Bounds on the Smallest Alphabet Size}
\label{sec:smallA}

From Theorem~\ref{thm:shortMDS} and Theorem~\ref{thm:shortMOA} we have the following bounds.
For $n=w$ the first and third bounds also hold
since the $q-1$ nonzero constant words form an $(n,n)_q$ MDSCWC for each $q \geq 2$.
\begin{lemma}
$~$
\begin{itemize}
\item For given $w$ and $n$ we have that $q_m (w,n) \leq q_m(w+1,n+1)$ and $q_s (w,n) \leq q_s(w+1,n+1)$.

\item For given $w$ and $n$ we have that $q_m (w,n) \leq q_m(w,n+1)$ and $q_s (w,n) \leq q_s(w,n+1)$.

\item If there exists an $(n+1,w,w+1)_q$ MOACWC for some $q$,
then $q_m (w,n) \leq q_m(w+1,n+1,w)$. If $q_s(w+1,n+1,w)$ exists, then $q_s (w,n) \leq q_s(w+1,n+1,w)$.
\end{itemize}
\end{lemma}

\begin{lemma}
\label{lem:specificB}
    For some special values of $w$ and $n$, we have
    \begin{enumerate}
        \item $q_m(2,n) = q_s(2,n) = 2$, $q_m(n,n) = q_s(n,n) = 2$.
        \item If $\ell \geq 2$, then $q_m(4, 2^{\ell} + 2) = q_m(2^{\ell}, 2^{\ell} + 2) = q_m(2^{\ell}, 2^{\ell} + 1) = 2^{\ell}$.
        \item If $q$ is a prime power, then $q_m(w,q+1) = q$ for $w \in \{ 3, q \}$.
        \item $q_m(w,5) = q_s(w,5) = 4$ for $w = 3,4$.
        \item $q_m(w,6) = 5$ for $w = 3,5$, and $q_m(4,6) = 4$.
        \item $q_m(3,8) = q_s(3,8) = 7$, and $q_m(4,8) = q_s(4,8) = 6$ or $7$.
        \item $q_m(7,8) = q_s(7,8) = 7$.
        \item $q_m(3,9) = q_s(3,9) = 8$, $q_m(8,9) = q_s(8,9) = 8$, and $q_m(4,9) = q_s(4,9) = 7$ or $8$.
    \end{enumerate}
\end{lemma}
\begin{proof}
$~$
    \begin{enumerate}
        \item For each $n \geq 2$ and $q \geq 2$, the words of length $n$ over $\Z_q$ whose coordinate sum is zero form
        an $(n,q^{n-1},2)_q$ MDS code. Its codewords of weight two form an $(n,2)_q$ MDSCWC. Therefore, $q_m(2,n) = q_s(2,n) = 2$. Similarly,
        the $q$ constant words form an $(n,q,n)_q$ MDS code. Its $q-1$ nonzero codewords form an $(n,n)_q$ MDSCWC. Thus $q_m(n,n) = q_s(n,n) = 2$.

        \item It is known that there exists a $[2^{\ell}+2, 3]_{2^{\ell}}$ and a $[2^{\ell}+2, 2^{\ell}-1]_{2^{\ell}}$ MDS code, respectively.
        The minimum weight codewords of these two MDS codes give a $(2^\ell +2,2^\ell)_{2^\ell}$ and a $(2^\ell +2,4)_{2^\ell}$ MDSCWC,
        respectively. By Lemma~\ref{lem:short1} the first also gives a $(2^\ell +1,2^\ell)_{2^\ell}$ MDSCWC. Theorem~\ref{thm:num8}(1) gives
        $q_m(4,2^\ell +2) \geq 2^\ell$, and Theorem~\ref{thm:num8}(2) gives $q_m(2^\ell,n)\geq 2^\ell$ for $n=2^\ell+1$ and $n=2^\ell +2$.
        This proves all three equalities.

        \item For a prime power $q\geq 3$, the minimum weight codewords of the $[q+1,q-1,3]_q$ and $[q+1,2,q]_q$ MDS codes
        of Theorem~\ref{thm:MDS_conjecture} give a $(q+1,3)_q$ and a $(q+1,q)_q$ MDSCWC, respectively.
        By Theorem~\ref{thm:num8}(1), $q_m(3,q+1)\geq (q+1)-3+2=q$,
        and by Theorem~\ref{thm:num8}(2), $q_m (q,q+1) \geq q$. Hence both equalities hold. For $q=2$ the result follows from part~(1).

        \item For each $w=3,4$, the minimum weight codewords of length-$5$ MDS codes give codes for alphabet of size 4 and 5.
        Theorems~\ref{thm:q_q-1_q+1}, \ref{thm:q_3_q+1}, and \ref{thm:q_4_q+1} give the codes for alphabet of size $6$.
        Thus, alphabets of size $4$, $5$, and $6$ are feasible. Every integer at least 3 is one of $3$, $4$, $5$ plus
        a nonnegative multiple of $3$, so Theorem~\ref{thm:const_union} yields the solution for alphabet sizes at least 4.
        Theorem~\ref{thm:num8} excludes smaller alphabet sizes at both weights. Therefore, $q_m(w,5)=q_s(w,5)=4$.

        \item Since $q_m(w,n) \geqslant n - w + 2$ and $q_m(w,n) \geqslant w$, then we have $q_m(3,6) = q_m(5,6) = 5$,
         because of the existence of $[6,4,3]_5$ and $[6,2,5]_5$ MDS codes. Similarly $q_m(4,6) = 4$
         since there exists a $[6,3,4]_4$ code.

        \item For each $w=3,4$, the minimum weight codewords of length-$8$ MDS code give codes for alphabet
        sizes $7,8,9,11$. Applying Theorems~\ref{thm:q_3_q+1} and~\ref{thm:q_4_q+1} with fields of size $9$ and $11$ gives
        codes of weights $3$ and $4$ over alphabet of size $10$ and $12$, respectively. Lemma~\ref{lem:short1} restricts those codes
        to length $8$. Thus, all alphabet sizes from $7$ to $12$ are feasible. Every integer at least $7$ is one
        of these six integers plus a nonnegative multiple of $6$, so Theorem~\ref{thm:const_union} yields a code
        for each alphabet size at least $7$. Theorem~\ref{thm:num8} yields $q_m(3,8) \geq 7$ and $q_m(4,8) \geq 6$.
        Hence, $q_m(3,8)=q_s(3,8)=7$. For weight $4$ both thresholds are $6$ if alphabet of size $6$ is feasible,
        and both are $7$ otherwise.

        \item For $q \in \{7,8,9,11\}$, the minimum weight codewords of an $[8,2,7]_q$ MDS code form an $(8,7)_q$ MDSCWC.
        These MDS codes exist by Theorem~\ref{thm:MDS_conjecture}. For $q=9,11$, Theorem~\ref{thm:q_q-1_q+1} gives
        a $(q,q-1)_{q+1}$ MDSCWC. Apply Type $\Delta$ shortening $q-8$ times to obtain an $(8,7)_{q+1}$ MDSCWC.
        Thus, there exists an $(8,7)_q$ MDSCWC for $7 \leq q \leq 12$. By Theorem~\ref{thm:const_union} combining
        any one of these codes with an $(8,7)_7$ MDSCWC increases the alphabet size by $6$. Hence there exists such a code
        for every $q\geq 7$. Theorem~\ref{thm:num8}(2) gives $q_m(7,8) \geq 7$. Therefore, $q_m(7,8) = q_s(7,8) = 7$.

        \item This part is solved similarly to the previous ones.
    \end{enumerate}
\end{proof}

It should be noted that more bounds like the ones in Lemma~\ref{lem:specificB} can be obtained, but we restrict ourselves to
the bounds given in the lemma.

For $n>w>d$ we obtain the following bounds from Theorem~\ref{thm:shortMOA}. For $n>w$ and $d=w$ the first and
third bounds follow from Theorem~\ref{thm:shortMDS}(3) and (1), respectively. For $n=w$ the same proofs for Type $\alpha$ and Type
$\Delta$ apply whenever the corresponding shortening is used, since the only support contains the last coordinate.
\begin{lemma}
Suppose that the triple $(n,d,w)$ admits an MOACWC over some alphabet. Then
\begin{itemize}
\item  If $d\geq 2$, then $q_m (w-1,n-1,d-1) \leq q_m(w,n,d)$ and $q_s (w-1,n-1,d-1) \leq q_s(w,n,d)$.

\item If $d < w-1$, then $q_m (w-1,n-1,d) \leq q_m(w,n,d)$ and $q_s (w-1,n-1,d) \leq q_s(w,n,d)$.

\item If $n>w$, then $q_m (w,n-1,d) \leq q_m(w,n,d)$ and $q_s (w,n-1,d) \leq q_s(w,n,d)$.
\end{itemize}
In each $q_s$ inequality, the right hand threshold is assumed to exist.
\end{lemma}

We complete this section with an upper bound on $q_s(w,n)$ which is akin and very similar to Corollary~\ref{cor:upper_qm}.
But, the proof required for the new upper bound is different from the one
required for Corollary~\ref{cor:upper_qm} as was proved in~\cite{Etz97}.

\begin{theorem}
If $m \geq 2$ and $2^m \geq n-1$ then for $2 \leq w \leq n$
$$
q_s (w,n) \leq 2^{2m+1} -2^{m+2} -2^{m+1} +5.
$$
\end{theorem}
\begin{proof}
For $m \geq 2$ and $2^m \geq n-1$ take an MDS code of length $n$ and minimum distance $w$ over $\F_{2^m}$ and $\F_{2^{m+1}}$.
The two alphabets (without the \emph{zero}) of sizes $2^m-1$ and $2^{m+1}-1$ are coprime.
By Frobenius Conductor theorem on the associated words of minimum weight we have by Theorem~\ref{thm:const_union} that
$$
q_s (w,n) \leq (2^m-2)(2^{m+1}-2)+1 = 2^{2m+1} -2^{m+2} -2^{m+1} +5.
$$
\end{proof}

\section{Conclusions and Future Research}
\label{sec:conclude}

We have considered two questions concerning the alphabet size of an MDSCWC and an MOACWC. The first
question is to find the smallest alphabet size for which a code with given parameters exists. The second question
is to find the smallest integer such that a code with the given parameters exists for every alphabet size greater
than or equal to this integer. In the process new constructions for MDSCWCs and MOACWCs were presented.

The paper gave a comprehensive treatment of the problem. However, many more results can be obtained
in this direction. These can be found by AI, but our goal was to provide a paper in which the only AI role was in verifying
the results too.

%


\end{document}